\documentclass[11pt,a4paper]{article}

\usepackage{amsmath,amssymb,amsthm}
\usepackage{geometry}
\usepackage{booktabs}
\usepackage{graphicx}
\usepackage{enumitem}
\usepackage[colorlinks=true,linkcolor=blue,citecolor=blue,urlcolor=blue]{hyperref}
\hypersetup{pdftitle={Quasilocal RPS thermodynamics for moving observers}}

\numberwithin{equation}{section}
\newcommand{\beq}{\begin{equation}}
\newcommand{\eeq}{\end{equation}}
\newcommand{\hatP}{\hat{P}}
\newcommand{\hatA}{\hat{A}}
\newcommand{\hatQ}{\hat{Q}}
\newcommand{\hatPhi}{\hat{\Phi}}
\newcommand{\gam}{\gamma}

\newcommand{\dd}{\mathrm{d}}

\title{\textbf{Quasilocal restricted phase space thermodynamics}\\
\textbf{for a radially moving observer}}

\author{Liu Zhao\\[2pt]
School of Physics, Nankai University, Tianjin 300071, China\\
email: \href{mailto:lzhao@nankai.edu.cn}{\texttt{[lzhao@nankai.edu.cn]}}}
\date{}

\begin{document}

\maketitle

\begin{abstract}
\noindent
Quasi-local restricted phase space (RPS) thermodynamics of a Reissner--Nordstr\"om black hole is recently formulated by Huang and Zhao for a static observer at finite radius $R$. We extend it to a radially moving observer with velocity $v$ defined covariantly as the speed measured by static Killing observers. Using the Booth--Mann quasi-local energy and the Tolman momentum work term, we treat $E_{\rm BM}(v,R)$ as a Helmholtz-type potential at fixed $v$ and obtain $\Pi=-\partial_v E_{\rm BM}$ in closed form; its Legendre transform $E=E_{\rm BM}+v\Pi$ restores the $v\,\dd\Pi$ term in the first law. A master formula yields the temperature, surface pressure, electric potential and chemical potential; the Euler relation, Gibbs--Duhem relation, homogeneity and Legendre duality $(v,\Pi)$ all hold. The two isocharge ensembles differ: at fixed $v$ the critical point shifts with velocity, whereas at fixed $\Pi$ the critical temperature is nearly constant and the critical charge decreases. At fixed $f$ the fixed-$v$ ensemble has a zero-temperature critical endpoint as $v\to1$: $x_c\to0.357391$, $\alpha_c\to0.0236301$ and finite $S_c$, while $T_c\propto\sqrt{1-v^2}$ and the entropy jump stays finite. A third ensemble, defined by the geodesic constraint $v^2=1-f(R)$, is constructed explicitly: its relation $E_{\rm ff}=(R/G)(\sqrt{2-f}-1)$ obeys the first law, Euler and Gibbs--Duhem relations, its temperature $T_{\rm ff}=T_H/\sqrt{2-f}$ stays finite at the horizon, and it has no fixed-charge transition. The observer has proper acceleration $a=\gamma a_{\rm stat}$ and $1/\gamma\le\Theta\le\gamma$; the Einstein--Planck law is recovered at infinity. $T$ is the thermodynamic conjugate of horizon entropy, not an operationally measured detector temperature; no extra Unruh term is added to the first law.

\par\smallskip\noindent\textbf{Keywords:} quasi-local RPS thermodynamics; moving observer; Booth--Mann energy; Tolman momentum work term; black hole phase transition

\end{abstract}

\section{Introduction}
\label{sec:intro}

Black hole thermodynamics has evolved from the traditional formalism \cite{BH1} through extended phase space thermodynamics (black hole chemistry) \cite{EPST} to the restricted phase space (RPS) formalism \cite{RPS1,Visser}, in which the cosmological constant is fixed while the Newton constant and the effective number of microscopic degrees of freedom $N=L^2/G$ (with $L$ the fixed UV cutoff length) are allowed to vary. The RPS construction restores first-order Euler homogeneity and allows the Euler relation, the Gibbs--Duhem relation and the first law to hold simultaneously; it has been applied to a wide class of black holes in higher dimensions and higher-curvature gravities \cite{RPS2}. Restricted phase space thermodynamics has recently been extended to black holes enclosed by a timelike boundary at finite radius $R$ \cite{I}: in this quasi-local RPS formalism the usual asymptotically-flat variables are supplemented by a conjugate pair $(\hat P,\hat A)$, with $\hat A=4\pi R^2/G$ the (rescaled) boundary area and $\hat P$ its surface pressure. The resulting system retains the characteristic RPS structure: a first law, an Euler relation, and first-order homogeneity in the extensive variables. The construction, however, assumes a \emph{static} observer at $r=R$. The extension to a non-static observer was listed as the first open problem in \cite{I}. The present work addresses it for both boosted and freely falling observers.

Two facts guide the extension. First, the quasi-local energy measured by a radially boosted observer was computed by Booth and Mann \cite{II} for Schwarzschild, and subsequently generalized to charged (RN) spacetimes in \cite{IIb}: for a Schwarzschild black hole,
\beq
E_{\rm BM}(v)=\gamma r\left(\sqrt{1-\frac{2mv^2}{r}}-\sqrt{1-\frac{2m}{r}}\right),
\qquad \gamma=(1-v^2)^{-1/2},
\eeq
Here $m=GM$ is the geometric (length-like) mass parameter; in the following sections $G$ is kept explicit and the metric mass is denoted by $M$. This expression tends to $m/\gamma$, not $\gamma m$, as $r\to\infty$. Booth and Mann attributed this to a radial momentum flux $j_\vdash$ through the boundary which ``draws off'' energy. Second, the momentum work term $\mathbf v\cdot \dd\mathbf p$ is an integral part of the relativistic first law, already present in Tolman's treatise \cite{IV}. There is a long-standing controversy between the Einstein--Planck law $T=T_0/\gamma$ and the Ott--Eddington law $T=\gamma T_0$, the latter dating from Ott's original analysis \cite{Ott}; the absence of a universal continuous temperature transformation was emphasized in \cite{LM}. Herrmann and Pohlig \cite{V} showed that omitting the momentum work term leads to the erroneous Eddington--Ott law, whereas including it yields the Planck transformation in flat space. Recent reassessments illustrate the persistence of this definitional ambiguity: Wallace \cite{Wallace} identified thermodynamic temperature with the energy--entropy derivative at fixed momentum and recovered the Einstein--Planck law, while cautioning that its operational significance is limited and that measures incorporating momentum transfer are often more useful; Pouryazdan and Vakili \cite{PV2026} found that an effective temperature inferred from the transformed energy density increases with velocity in a system-dependent way, favoring the Ott--Eddington interpretation. Detector-based calculations in curved spacetime further show that an operationally measured temperature depends on both the trajectory and the quantum state of the field \cite{UdW}.

The moving observer is treated as an independent thermodynamic degree of freedom, with the velocity $v$ and its conjugate momentum $\Pi$ forming a new pair in the fundamental relation. The momentum work term is essential: without it the momentum conjugate acquires the wrong sign and the Euler structure of the theory is lost. With this term the full RPS structure is recovered, and all associated thermodynamic quantities can be obtained \emph{analytically} from $E_{\rm BM}(v,R)$. The operational status of $T$ is discussed in Sec.~\ref{sec:unruh}.

After setting up the quasi-local variables and the boosted observer in Sec.~\ref{sec:static}, Sec.~\ref{sec:mom} derives the thermodynamic structure, the identities it satisfies and the limiting expansions. Section~\ref{sec:phase} studies phase transitions in the two isocharge ensembles, Sec.~\ref{sec:freefall} constructs the free-fall ensemble, Sec.~\ref{sec:unruh} examines proper acceleration and its thermal interpretation, and Sec.~\ref{sec:concl} concludes.

\section{Quasi-local variables at finite radius}
\label{sec:static}

We consider the Reissner--Nordstr\"om geometry
\beq
\dd s^2=-f(r)\dd t^2+f^{-1}(r)\dd r^2+r^2\dd\Omega^2,\qquad
f(r)=1-\frac{2GM}{r}+\frac{GQ^2}{r^2},
\label{eq:2.1}
\eeq
with outer horizon $f(r_h)=0$, i.e.
\beq
M=\frac{r_h}{2G}+\frac{Q^2}{2r_h}.
\label{eq:2.2}
\eeq
The background is $f_0(r)=1$. Following the Brown--York construction \cite{BY}, for a static observer at $r=R$ the subtracted quasi-local energy and surface pressure are
\beq
E_0=\frac{R}{G}\big(1-\sqrt{f}\big),\qquad
\hatP=\frac{1}{8\pi R}\left[\frac{1-GM/R}{\sqrt f}-1\right],\qquad
\hatA=\frac{4\pi R^2}{G},
\label{eq:2.3}
\eeq
where $f\equiv f(R)$. The temperature is Tolman-redshifted,
\beq
T_R=\frac{T_H}{\sqrt f},\qquad
T_H=\frac{r_h^2-GQ^2}{4\pi r_h^3},
\label{eq:2.4}
\eeq
and the entropy, rescaled potential, and chemical potential are
\beq
S=\frac{\pi r_h^2}{G},\qquad
\hatPhi_R=\frac{\sqrt G\,Q}{L\sqrt f}\left(\frac1{r_h}-\frac1R\right),\qquad
\mu_R=\frac{R}{2L^2}\left[1-\sqrt f+\frac{GQ^2}{R\sqrt f}\left(\frac1R-\frac1{r_h}\right)\right].
\label{eq:2.5}
\eeq
The rescaled charge and the dimensionless microscopic degree of freedom are
\beq
\hatQ=Q\sqrt N=\frac{QL}{\sqrt G},\qquad
N=\frac{L^2}{G}\quad\Longleftrightarrow\quad G=\frac{L^2}{N},
\label{eq:2.6}
\eeq
so that
\beq
r_h=\sqrt{\frac{GS}{\pi}},\qquad
R=\sqrt{\frac{G\hatA}{4\pi}},\qquad
Q=\frac{\hatQ}{\sqrt N}.
\label{eq:2.7}
\eeq
The entropy and boundary area are those of the static $t=\mathrm{const}$ slice terminated at the timelike boundary $r=R$; these reference data are kept when the observer at $R$ moves, in the spirit of the Booth--Mann construction with a nonorthogonal boundary \cite{II}. The static thermodynamics is summarized by
\begin{align}
\dd E_0&=T_R\,\dd S-\hatP\,\dd\hatA+\hatPhi_R\,\dd\hatQ+\mu_R\,\dd N,
\label{eq:2.8}\\
E_0&=T_RS-\hatP\hatA+\hatPhi_R\hatQ+\mu_RN,
\label{eq:2.9}\\
-S\,\dd T_R+\hatA\,\dd\hatP-\hatQ\,\dd\hatPhi_R-N\,\dd\mu_R&=0.
\label{eq:2.10}
\end{align}

\label{sec:boost}
The observer is characterized geometrically by its four-velocity $u^\mu=\dd x^\mu/\dd\tau$, a unit timelike tangent vector defined with the proper time $\tau$ and hence independent of any choice of worldline parameter. A numerical speed requires a reference frame; outside the horizon the static Killing field $\xi^\mu=(\partial_t)^\mu$, with $-\xi^2=f(r)>0$, supplies the canonical choice $u_{\rm s}^\mu=\xi^\mu/\sqrt{-\xi^2}$ and the outward radial unit normal $n^\mu=\nabla^\mu(-\xi^2)/|\nabla(-\xi^2)|$. The boost rapidity $\eta$ between $u^\mu$ and this frame is the scalar
\[
\cosh\eta=-\frac{u\cdot\xi}{\sqrt{-\xi^2}},\qquad
\sinh\eta=u\cdot n,\qquad
v\equiv\tanh\eta=\frac{u\cdot n}{-u\cdot\xi/\sqrt{-\xi^2}} .
\]
Thus $v$ is the speed measured in the local orthonormal frame of the static observer at $r=R$. As a ratio of scalar contractions it depends on neither the coordinates nor the parametrization of the worldline; the coordinate speed $\dd r/\dd t=vf$, by contrast, is not invariant. In the coordinates of \eqref{eq:2.1}, $u_{\rm s}^\mu=f^{-1/2}\delta^\mu_t$ and $n^\mu=\sqrt f\,\delta^\mu_r$, so that
\beq
u^\mu=\gam\big(u_{\rm s}^\mu+v\,n^\mu\big)
=\left(\frac{\gam}{\sqrt f},\ \gam v\sqrt f,\ 0,\ 0\right),
\qquad \gam=\cosh\eta=(1-v^2)^{-1/2}.
\label{eq:2.11}
\eeq
Generalizing the Booth--Mann result \cite{II} to RN (where $1-f=2GM/R-GQ^2/R^2$), the quasi-local energy is \cite{IIb}
\beq
E_{\rm BM}(v,R)=\frac{\gam R}{G}\Big[u-\sqrt f\Big],\qquad
u\equiv\sqrt{1-v^2\big(1-f(R)\big)}.
\label{eq:2.12}
\eeq
Several checks are immediate: $v=0$ gives $E_0$ in \eqref{eq:2.3}; setting $Q=0$ recovers Eq.~(46) of \cite{II}; as $R\to r_h$, $f\to0$, $u\to\gam^{-1}$, so $E_{\rm BM}\to r_h/G$ independently of $v$. The free-fall limit $v_{\rm ff}^2=1-f$, $\gam=f^{-1/2}$ gives
\beq
E_{\rm BM}^{\rm ff}(R)=\frac{R}{G}\big[\sqrt{2-f}-1\big].
\label{eq:2.13}
\eeq
Equation \eqref{eq:2.12} is the subtracted \emph{geometric} part of the Booth--Mann quasi-local energy. The full quasi-local energy of a charged spacetime also contains a gauge-dependent electromagnetic matter term \cite{IIb}; that term is not included in the thermodynamic potential adopted here. The charge dependence of \eqref{eq:2.12} already enters through $f(R)$; the omitted $Q\Phi$-type Booth--Mann matter term carries the boost factor $\gamma\sqrt f$, so including it would make $T$, $\Pi$ and $\hat\Phi$ gauge dependent and would remove the common boost factor $\Theta$ of $T$ and $\hat\Phi$ in \eqref{eq:3.19}. Since the Euler, Gibbs--Duhem, homogeneity and Legendre relations hold for either potential, they cannot discriminate between the two choices; we therefore keep the gauge-invariant geometric subtraction. Once the electromagnetic term is excluded, $\hat\Phi=\partial_{\hatQ}E_{\rm BM}|_v$ is the charge conjugate of this geometric energy; at $v=0$ it reduces to the horizon-normalized potential $\hat\Phi_R\propto 1/r_h-1/R$ of \eqref{eq:2.5}, in agreement with \cite{IIb}. All intensives below are conjugates of the geometric energy \eqref{eq:2.12}. Booth and Mann also note that the reference observers used in the subtraction have boost factor $\tilde\gamma=\gamma u$ rather than $\gamma$; this distinction is immaterial for \eqref{eq:2.12} but matters when comparing with the unsubtracted quantities.

\section{Thermodynamics of the boosted observer}
\label{sec:mom}

We define the relative momentum as the negative conjugate of $E_{\rm BM}$ with respect to $v$, at fixed $(S,\hatA,\hatQ,N)$:
\beq
\Pi\equiv-\partial_vE_{\rm BM}|_{S,\hatA,\hatQ,N}.
\label{eq:3.1}
\eeq
Using $\partial_v\gam=\gam^3v$ and $\partial_v u=-(1-f)v/u$, together with the identity
\beq
(1-f)(1-v^2)=u^2-f=(u-\sqrt f)(u+\sqrt f),
\label{eq:3.2}
\eeq
one finds the closed form
\beq
\Pi=\frac{R}{G}\,\gam^3v\,\frac{\sqrt f\,(u-\sqrt f)}{u}
=\frac{R}{G}\,\frac{\gam^3 v\sqrt f}{\sqrt{1-v^2+v^2f}}
\Big[\sqrt{1-v^2+v^2f}-\sqrt f\Big].
\label{eq:3.3}
\eeq
Since $u>\sqrt f$ for $0<v<1$ and $R>r_h$, we have $\Pi>0$ for $v>0$. Expanding at small $v$,
\beq
\Pi=\frac{R}{G}\sqrt f\,\big(1-\sqrt f\big)\,v+O(v^3),
\label{eq:3.4}
\eeq
with a positive inertia coefficient $\frac RG\sqrt f(1-\sqrt f)$. (The factor $\sqrt f$ must be retained at finite $R$; it tends to unity only as $R\to\infty$.) The expansion is uniform in $R$ at fixed $v<1$: as $R\to\infty$ the coefficient tends to $M$, consistent with $\Pi\to\gamma E_0v$ in \eqref{eq:3.30}. It breaks down when $v\to1$ at fixed $R$, where $\gamma$ diverges.

The quasi-local energy $E_{\rm BM}$ is a potential at fixed $v$. Define
\beq
E\equiv E_{\rm BM}+v\Pi .
\label{eq:3.5}
\eeq
From $\Pi=-\partial_vE_{\rm BM}$,
\begin{align}
\dd E_{\rm BM}&=T\,\dd S-\hatP_*\,\dd\hatA+\hatPhi\,\dd\hatQ+\mu\,\dd N-\Pi\,\dd v,
\label{eq:3.6}\\
\dd E&=\dd E_{\rm BM}+v\,\dd \Pi+\Pi\,\dd v
=T\,\dd S-\hatP_*\,\dd\hatA+\hatPhi\,\dd\hatQ+\mu\,\dd N+v\,\dd \Pi .
\label{eq:3.7}
\end{align}
Equation \eqref{eq:3.7} is the first law including the Tolman momentum work term $v\,\dd \Pi$. The two potentials are related by
\beq
E=E_{\rm BM}-v\,\partial_vE_{\rm BM},\qquad
\partial_\Pi E=v .
\label{eq:3.8}
\eeq
As a general property of the Legendre transform,
\beq
\partial_SE|_{\Pi}
=\partial_SE_{\rm BM}|_{v},
\label{eq:3.9}
\eeq
and similarly for the other extensive variables; the cross terms $\mp \Pi\,\partial_v$ cancel. Thus the intensives can be computed from $E_{\rm BM}$ at fixed $v$, which is technically simpler. The Legendre change of variables has a thermodynamic precedent: Callen and Horwitz \cite{CH1971} stressed the fundamental role of the enthalpy in confined systems, the analogue of $E=E_{\rm BM}+v\Pi$ for the boost pair $(v,\Pi)$, while arguing that the center-of-mass momentum is not an appropriate independent thermodynamic variable. Here the additional pair instead encodes the observer's boost relative to the finite-radius boundary, and $S$ remains the horizon entropy.

\label{sec:intensive}
With the potential and its differential in hand, the intensive variables follow from a single formula:
For any parameter $\xi\in (S,\hatA,\hatQ,N)$, hold all $\xi'\in (S,\hatA,\hatQ,N)$ fixed except $\xi$ and differentiate \eqref{eq:2.12} at fixed $v$ yields
\beq
\partial_\xi E_{\rm BM}
=-\frac{\gam R}{2G}\,\mathcal K\,\partial_\xi f
+\gam\,\partial_\xi\!\left(\frac RG\right)\big(u-\sqrt f\big),
\qquad
\mathcal K\equiv\frac1{\sqrt f}-\frac{v^2}{u}.
\label{eq:3.10}
\eeq
Here $\partial_\xi u=(v^2/2u)\,\partial_\xi f$ was used. The partial derivatives of the geometric quantities are
\begin{align}
\partial_S R&=0,\qquad \partial_S f=-\frac{2GT_H}{R},
\label{eq:3.11}\\
\partial_{\hatA}R&=\frac{G}{8\pi R},\qquad
\partial_{\hatA}f=\frac{G}{8\pi R}\,f'(R),
\qquad f'(R)=\frac{2GM}{R^2}-\frac{2GQ^2}{R^3},
\label{eq:3.12}\\
\partial_{\hatQ}R&=0,\qquad
\partial_{\hatQ}f=-\frac{2GQ}{R}\,\frac{\sqrt G}{L}
\left(\frac1{r_h}-\frac1R\right),
\label{eq:3.13}\\
\partial_N\!\left(\frac RG\right)&=\frac{R}{2GN},\qquad
\partial_N f=\frac{GQ^2}{NR}\left(\frac1{r_h}-\frac1R\right).
\label{eq:3.14}
\end{align}
Equation \eqref{eq:3.11} follows from $f(R)=1-(r_h+GQ^2/r_h)/R+GQ^2/R^2$ and $\partial_{r_h}f(R)=-4\pi T_Hr_h/R$ together with $\partial_Sr_h=G/(2\pi r_h)$; \eqref{eq:3.14} follows from $G=L^2/N$ and the scaling $r_h,R,Q\propto G^{1/2}$ at fixed $(S,\hatA,\hatQ,L)$.

From \eqref{eq:3.10} and \eqref{eq:3.11},
\beq
T=\partial_SE_{\rm BM}|_v
=\gam\,T_H\,\mathcal K
=\gam T_H\left[\frac1{\sqrt f}-\frac{v^2}{\sqrt{1-v^2+v^2f}}\right].
\label{eq:3.15}
\eeq

From \eqref{eq:3.10} and \eqref{eq:3.12},
\beq
\hatP_*=-\frac{\gam}{8\pi R}\left[(u-\sqrt f)
+\frac{R f'(R)}{2}\left(\frac{v^2}{u}-\frac1{\sqrt f}\right)\right].
\label{eq:3.16}
\eeq
At $v=0$ this reduces to the static $\hatP$ of \eqref{eq:2.3}, since $Rf'(R)/2+f=1-GM/R$ by \eqref{eq:2.1}--\eqref{eq:2.2}.

From \eqref{eq:3.10} and \eqref{eq:3.13},
\beq
\hatPhi=\frac{\sqrt G\,Q}{L}\left(\frac1{r_h}-\frac1R\right)\gam\,\mathcal K
=\hatPhi_R\,\sqrt f\,\gam\,\mathcal K .
\label{eq:3.17}
\eeq
At $v=0$, $\gam\mathcal K=1/\sqrt f$, recovering $\hatPhi_R$ of \eqref{eq:2.5}.

From \eqref{eq:3.10} and \eqref{eq:3.14},
\beq
\mu=\frac{1}{2N}\left[E_{\rm BM}
-\gam Q^2\,\mathcal K\left(\frac1{r_h}-\frac1R\right)\right].
\label{eq:3.18}
\eeq
At $v=0$ this reduces to $\mu_R$ of \eqref{eq:2.5}.

The temperature, potential, and chemical potential share the factor $\gam\mathcal K$:
\beq
T=\frac{T_H}{\sqrt f}\,(\sqrt f\,\gam\mathcal K),\qquad
\hatPhi=\hatPhi_R\,(\sqrt f\,\gam\mathcal K),\qquad
\mu=\mu_R+\frac{E_{\rm BM}-E_0}{2N}-\frac{Q^2(\gam\mathcal K-1/\sqrt f)}{2N}\left(\frac1{r_h}-\frac1R\right).
\label{eq:3.19}
\eeq
The dimensionless boost factor is
\beq
\Theta(v,f)\equiv\sqrt f\,\gam\,\mathcal K
=\gam\left[1-\frac{v^2\sqrt f}{\sqrt{1-v^2+v^2f}}\right],
\label{eq:3.20}
\eeq
so that $T(v)=T_R\,\Theta$ and $\hatPhi(v)=\hatPhi_R\,\Theta$. Its limiting behavior is examined below.

\label{sec:consistency}
The extended system also satisfies the structural relations familiar from RPS thermodynamics.

The Euler relation at fixed $v$ takes the form
\beq
E_{\rm BM}=TS-\hatP_*\hatA+\hatPhi\hatQ+\mu N .
\label{eq:3.21}
\eeq
At fixed $v$ and $L$, $E_{\rm BM}$ is homogeneous of degree one in $(S,\hatA,\hatQ,N)$: under the scaling \eqref{eq:3.25} one has $G\to G/\lambda$ while $r_h$, $R$, $f$ and $u$ are unchanged, so $E_{\rm BM}\propto R/G\to\lambda E_{\rm BM}$. Euler's theorem then gives $E_{\rm BM}=S\partial_SE_{\rm BM}+\hatA\partial_{\hatA}E_{\rm BM}+\hatQ\partial_{\hatQ}E_{\rm BM}+N\partial_NE_{\rm BM}$, which is \eqref{eq:3.21} after inserting \eqref{eq:3.6}. The same result follows by direct substitution of \eqref{eq:3.15}--\eqref{eq:3.18}, with identity \eqref{eq:3.2} canceling the $u$-dependent terms; the difference between the two sides vanishes identically. The homogeneity and the four partial derivatives are worked out in Appendix~\ref{app:intensive}.

Adding $v\Pi$ to both sides of \eqref{eq:3.21} and using $E=E_{\rm BM}+v\Pi$ gives the Euler relation for the energy potential:
\beq
E=TS-\hatP_*\hatA+\hatPhi\hatQ+\mu N+v\Pi .
\label{eq:3.22}
\eeq

Taking the total differential of \eqref{eq:3.22},
\begin{align}
\dd E&=T\,\dd S+S\,\dd T-\hatP_*\,\dd\hatA-\hatA\,\dd\hatP_*
+\hatPhi\,\dd\hatQ+\hatQ\,\dd\hatPhi+\mu\,\dd N+N\,\dd\mu+v\,\dd \Pi+\Pi\,\dd v .
\end{align}
Subtracting the first law \eqref{eq:3.7} yields
\beq
-S\,\dd T+\hatA\,\dd\hatP_*-\hatQ\,\dd\hatPhi-N\,\dd\mu-\Pi\,\dd v=0 .
\label{eq:3.24}
\eeq

With $L$ fixed, scale the extensive variables as
\beq
(S,\hatA,\hatQ,N,\Pi)\ \longrightarrow\ \lambda\,(S,\hatA,\hatQ,N,\Pi),\qquad \lambda>0,
\label{eq:3.25}
\eeq
while $v$ (a zero-order intensive) is unchanged. Then
\beq
E(\lambda S,\lambda\hatA,\lambda\hatQ,\lambda N,\lambda \Pi)=\lambda\,E(S,\hatA,\hatQ,N,\Pi).
\label{eq:3.26}
\eeq
Under \eqref{eq:3.25}, $G=L^2/N\to G/\lambda$, while $r_h=\sqrt{GS/\pi}$ and $R=\sqrt{G\hatA/(4\pi)}$ are invariant because $S/N$ and $\hatA/N$ are unchanged. $Q=\hatQ\sqrt G/L$ scales as $\sqrt\lambda$, so $GQ^2$ is invariant; hence $f(R)$ and $u$ are invariant. From \eqref{eq:2.12} and the first expression in \eqref{eq:3.3}, both $E_{\rm BM}\propto R/G$ and $\Pi\propto R/G$ scale linearly with $\lambda$. Since $v$ is fixed, $E=E_{\rm BM}+v\Pi$ also scales linearly. The scaling \eqref{eq:3.25} is the RPS one at fixed $L$, not a geometric length rescaling at fixed $G$, which would give $S,\hatA\propto\lambda^2$. Since $\Pi$ carries weight $\lambda^1$, it can be regarded as a fifth extensive variable with $v$ as its zero-order intensive conjugate; combining \eqref{eq:3.26} with Euler's theorem also reproduces \eqref{eq:3.22}.

The pair $(v,\Pi)$ obeys
\beq
\Pi=-\partial_vE_{\rm BM},\qquad
v=\partial_\Pi E,\qquad
\partial_XE|_{\Pi}
=\partial_XE_{\rm BM}|_{v},
\quad X\in\{S,\hatA,\hatQ,N\}.
\label{eq:3.27}
\eeq
The first relation is the definition \eqref{eq:3.1}. For the second, differentiate \eqref{eq:3.5} at fixed $(S,\hatA,\hatQ,N)$: $\partial_\Pi E=(\partial_vE_{\rm BM})(\partial_\Pi v)+v+\Pi\,\partial_\Pi v=v$. For the third, $\partial_XE=\partial_XE_{\rm BM}+(\partial_vE_{\rm BM}+\Pi)\partial_Xv=\partial_XE_{\rm BM}$, since $\partial_vE_{\rm BM}+\Pi=0$. The first law \eqref{eq:3.7}, Euler relation \eqref{eq:3.22}, Gibbs--Duhem relation \eqref{eq:3.24}, homogeneity \eqref{eq:3.26} and Legendre duality \eqref{eq:3.27} therefore hold together.

\label{sec:limits}
Several limits clarify the physical content of these results. At small $v$, expanding \eqref{eq:3.15} and \eqref{eq:2.12} gives
\begin{align}
\frac{T}{T_R}&=1+\frac{1-2\sqrt f}{2}\,v^2+O(v^4),
\label{eq:3.28}\\
E_{\rm BM}&=E_0+\frac{R}{2G}\big(f-\sqrt f\big)v^2+O(v^4),
\label{eq:3.29}
\end{align}
and the momentum expansion has already appeared in \eqref{eq:3.4}.
Equation \eqref{eq:3.29} shows that $E_{\rm BM}$ has a maximum at $v=0$ and decreases with $|v|$: the boosted observer's quasi-local energy is not a conserved Killing energy.

The opposite geometric limit is obtained by moving the boundary to infinity, $R\to\infty$. Then $f\to1$, $u\to1$, and $\gam\mathcal K\to\gam(1-v^2)=1/\gam$. Consequently
\beq
E_{\rm BM}\ \to\ \frac{E_0}{\gam},\qquad
\Pi\ \to\ \gam E_0\,v,\qquad
T\ \to\ \frac{T_R|_{R\to\infty}}{\gam},\qquad
\mu\ \to\ \frac{\mu_R|_{R\to\infty}}{\gam},
\label{eq:3.30}
\eeq
and $E=E_{\rm BM}+v\Pi\to\gam E_0$. Here the restriction $|_{R\to\infty}$ denotes evaluation at $r=R$ followed by the asymptotic limit $R\to\infty$, so that $T_R|_{R\to\infty}=T_H$ and $\mu_R|_{R\to\infty}$ is the large-$R$ boundary chemical potential. These are precisely the Planck transformation law and the standard relativistic energy--momentum relation, in agreement with \cite{IV,V}; the chemical potential carries the same factor $\mu\to\mu_R|_{R\to\infty}/\gam$, so that $\mu/T$ is invariant, in agreement with the rule of Hao, Liu and Zhao \cite{III} derived from Gibbs--Duhem invariance, here recovered in the asymptotic limit. The approach is $O(1/R)$. This limit also shows that $v\to1$ and $f\to0$ do not commute: at fixed $v<1$ one finds $\Theta\to\gamma$, whereas at fixed $f>0$ one finds $\Theta\to0$ as $v\to1$. The ordering matters for the ultrarelativistic limit considered next, and the near-horizon statements in Sec.~\ref{sec:unruh} likewise assume that $v$ is held fixed first.

With this ordering understood, take the boost itself to the limit at fixed $f$. Writing $\varepsilon=1-v^2$,
\beq
\frac{T}{T_H}
=\frac{1}{\sqrt\varepsilon}\left[\frac1{\sqrt f}
-\frac{1-\varepsilon}{\sqrt{f+\varepsilon(1-f)}}\right]
=\sqrt\varepsilon\,\frac{1+f}{2f^{3/2}}+O(\varepsilon^{3/2})
\ \longrightarrow\ 0 .
\label{eq:3.31}
\eeq
At fixed $f$ (hence fixed $R$), the temperature vanishes in the null-boost limit.

The interpolation between the regimes is controlled by the boost factor introduced in \eqref{eq:3.20}. At finite $R$, $\Theta$ differs from $1/\gam$; the deviation is the gravitational correction specific to finite distance. For example with $f\simeq0.483$, $\Theta(0.5,f)\simeq0.940$ while $1/\gam\simeq0.866$.

\section{Phase transitions}
\label{sec:phase}

The two ensembles studied below share the same isocharge setting, with $(\hatA,\hatQ,N)$ fixed throughout; they differ only in which member of the boost pair $(v,\Pi)$ is held fixed. In the fixed-$v$ ensemble the critical point is a horizontal inflection point of $T(v,S)=T_R(S)\Theta(v,f(S))$, i.e.\ the simultaneous zeros of $\partial_ST|_{v,\hatA,\hatQ,N}$ and $\partial_S^2T|_{v,\hatA,\hatQ,N}$. At $v=0$ these conditions reduce to those of the static theory \cite{I}, whose critical data are
\beq
S_c=\frac{5\hatA}{4(2+\sqrt5)^2},\qquad
\hatQ_c=\frac{\hatA^{1/2}N^{1/2}}{2(2+\sqrt5)\sqrt\pi},\qquad
T_c(0)=\frac{(2+\sqrt5)^{3/2}}{5^{5/4}\sqrt\pi L}\frac{N^{1/2}}{\hatA^{1/2}},
\label{eq:4.1}
\eeq
or, with $x=r_h/R$ and $\alpha=GQ^2/R^2$, $x_c=5-2\sqrt5$ and $\alpha_c=(\sqrt5-2)^2$; the algebra is given in Appendix~\ref{app:critical}.

At $v\neq0$ the boost factor depends on $S$ through $f(R)$, because $\partial_Sf=-2GT_H/R\neq0$. Hence
\beq
\left.\partial_ST\right|_v=\Theta\,\partial_ST_R+T_R\,\partial_S\Theta ,
\label{eq:4.2}
\eeq
and the static critical point is \emph{not} a critical point of $T|_v$: the critical values $S_c(v),\hatQ_c(v)$ move with $v$, and $T_c(v)$ is not simply $T_c(0)\Theta(v,f_c)$. The coupled conditions
\beq
\left.\partial_ST\right|_{v,\hatA,\hatQ,N}=0,\qquad
\left.\partial_S^2T\right|_{v,\hatA,\hatQ,N}=0
\label{eq:4.3}
\eeq
must be solved at each $v$. For illustration we set $G=L=N=1$, $\hatA=4\pi$ (so $R=1$) and $v=0.3,0.6,0.9$: the shifts of $(S_c,\hatQ_c^2)$ are $(-4.2\%,-5.3\%)$, $(-18.5\%,-22.0\%)$ and $(-44.5\%,-48.5\%)$, and $T_cR=0.18468,0.17725,0.12299$ versus $T_c(0)R=0.18559$. A naive rescaling $T_c(0)\Theta(v,f_c)$, which treats the boost factor as state-independent, would give $0.18286,0.17100,0.11852$, underestimating the exact values by $1\%$--$4\%$. The shift matters because $\alpha_c$ decreases with $v$ and eventually leaves the charge range in which a static isocharge transition exists.

The small-$v$ sign criterion must be applied at the critical state, not at an arbitrary radius. From \eqref{eq:3.28}, $\partial_v^2T|_{v=0}=T_R(1-2\sqrt f)$, so the local-in-$v$ shift changes sign at $f=1/4$. Along the fixed-$v$ critical line, however, $f_c=f(R_c)$ stays in $0.422291\le f_c\le0.600121$ for $0\le v\le1$ (for example $f_c=0.422291,\,0.433992,\,0.475638,\,0.562411$ at $v=0,\,0.3,\,0.6,\,0.9$), always above $1/4$. Direct continuation of \eqref{eq:4.3} gives $\partial_vT_c<0$ throughout this ensemble: $T_cR$ decreases from $0.185589$ at $v=0$ to $0.122985$ at $v=0.9$ and vanishes as $v\to1$. The bound $1/\gamma\le\Theta\le\gamma$ proved in Sec.~\ref{sec:unruh} remains consistent with this monotonic decrease.

The second ensemble is again isocharge and iso-area, with $(\hatA,\hatQ,N)$ fixed; the difference is that the momentum $\Pi$ conjugate to $v$ is held fixed in place of $v$ itself. This fixed-$\Pi$ ensemble should be read as a Legendre surface allowed by the thermodynamic structure, not as a directly realizable observational ensemble: an observer prepares a velocity $v$, whereas $\Pi$ is a thermodynamic conjugate defined through $E_{\rm BM}$. It is nevertheless useful for comparing how the critical data depend on the choice of thermodynamic potential. Then $v=v(S,\hatA,\hatQ,N;\Pi)$ is determined implicitly by \eqref{eq:3.3} and varies along the process. The critical point must be found from the coupled conditions
\beq
\left.\partial_ST\right|_{\Pi,\hatA,\hatQ,N}=0,
\qquad
\left.\partial_S^2T\right|_{\Pi,\hatA,\hatQ,N}=0,
\label{eq:4.4}
\eeq
For $\Pi>0$ these conditions have no static counterpart, since $\Pi\equiv0$ when $v=0$; the $\Pi=0$ row of Table~\ref{tab:critP} is the static critical point. Solving \eqref{eq:4.4} numerically with $G=L=N=1$, $\hatA=4\pi$ gives the critical line shown in Table~\ref{tab:critP}.

\begin{table}[ht]
\centering
\caption{Critical data at fixed $\Pi$ for $\hat A=4\pi$, $G=L=N=1$. The last column is the velocity $v_c$ at the critical point, and $\epsilon_c=\max(|\partial_x\ln T|_\Pi,|\partial_x^2\ln T|_\Pi)$ evaluates the two critical conditions at the printed rounded values (the unrounded solutions have $\epsilon_c<1.2\times10^{-11}$).}
\label{tab:critP}
\begin{tabular}{cccccc}
\toprule
$\Pi$ & $x_c=r_h/R$ & $\alpha_c=GQ^2/R^2$ & $T_cR$ & $v_c$ & $\epsilon_c$ \\
\midrule
0.00 & 0.527864 & 0.055728 & 0.185589 & 0.000 & $1.1\times10^{-5}$ \\
0.02 & 0.527128 & 0.055382 & 0.185595 & 0.087 & $4.0\times10^{-5}$ \\
0.05 & 0.523385 & 0.053641 & 0.185605 & 0.212 & $3.1\times10^{-5}$ \\
0.10 & 0.511235 & 0.048177 & 0.185422 & 0.386 & $3.4\times10^{-5}$ \\
0.15 & 0.493316 & 0.040494 & 0.184742 & 0.521 & $3.8\times10^{-5}$ \\
\bottomrule
\end{tabular}
\end{table}

Two features distinguish this ensemble from the fixed-$v$ one. First, $T_c$ is nearly independent of $\Pi$ (it changes by less than $0.5\%$ over $\Pi\in[0,0.15]$), whereas at fixed $v$ it falls by about $34\%$ over $v\in[0,0.9]$. Second, $\alpha_c$ and $S_c$ still decrease appreciably with $\Pi$ (by $27\%$ and $13\%$, respectively, over the same range). This follows from the Legendre structure \eqref{eq:3.9}, $\partial_SE|_\Pi=\partial_SE_{\rm BM}|_v=T$: relative to the fixed-$v$ ensemble, the additional dependence of $T(S;\Pi)$ enters through the state-dependent boost $v(x;\Pi)$, while the explicit dependence on $S$ through $T_H$ and $f$ is common to both ensembles. The shift of the critical charge is obtained by solving the coupled conditions \eqref{eq:4.4} and is summarized in Table~\ref{tab:critP}: within the tabulated range the swallow tail survives at $\Pi=0.15$ only for charges with $\alpha<\alpha_c(0.15)\simeq0.0405$.

The constant-momentum temperature of Wallace \cite{Wallace} has a thermodynamic counterpart in this ensemble. Because \eqref{eq:3.9} gives $T=\partial_SE|_\Pi$ and $\Pi\to\gam E_0v$ as $R\to\infty$, the fixed-$\Pi$ surface imposes asymptotically the same constraint used in that definition; the critical data above show that $T_c$ then varies by less than $0.5\%$ while $\alpha_c$ falls by $27\%$ over $\Pi\in[0,0.15]$. At finite $R$ the identification is only asymptotic: $\Pi$ carries the factor $\sqrt f$ and is the conjugate of the observer's boost rather than the mechanical momentum.

\begin{figure}[ht]
\centering
\includegraphics[width=0.9\linewidth]{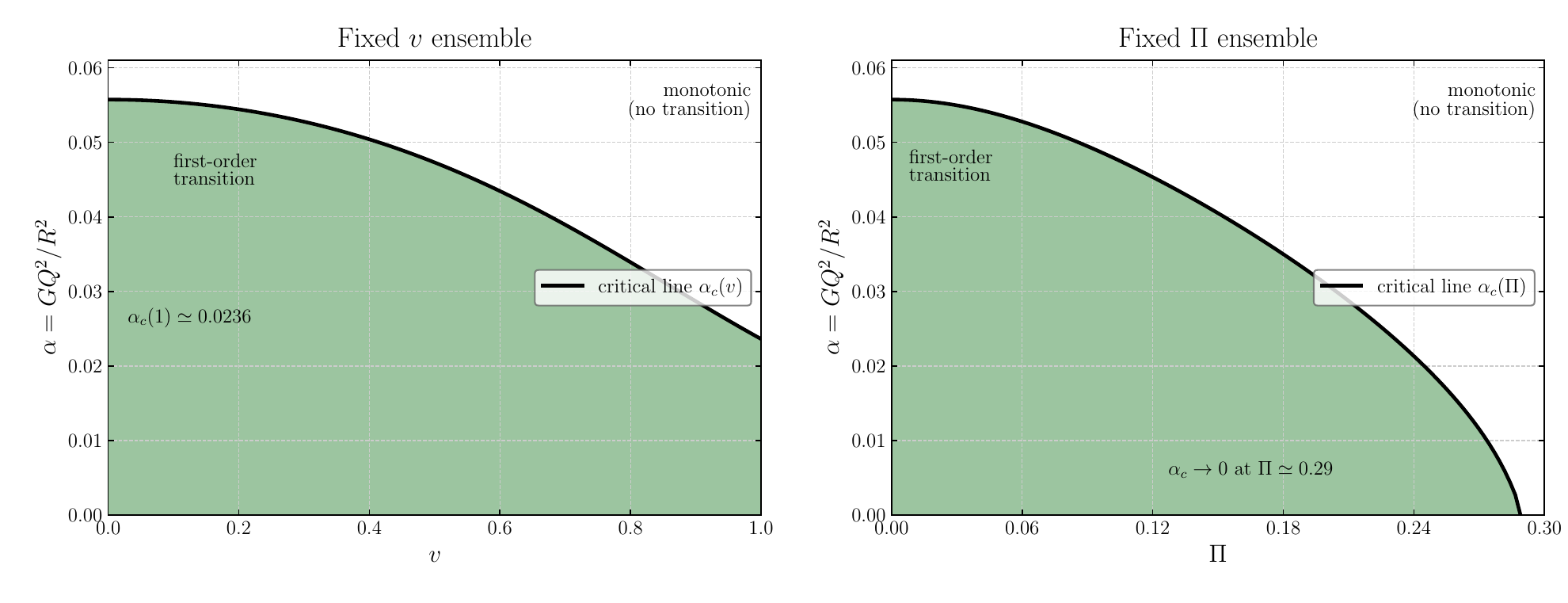}
\caption{Critical lines $\alpha_c(v)$ (left) and $\alpha_c(\Pi)$ (right) for $\hat A=4\pi$ and $G=L=N=1$ (hence $R=1$), with $\alpha\equiv GQ^2/R^2$. Shaded regions have a multivalued $T$--$S$ relation and support a first-order transition; unshaded regions have a monotonic $T$--$S$ relation and no transition. The curves delimit the transition region in each ensemble.}
\label{fig:critlines}
\end{figure}

It is useful to express the two critical lines in closed form and to determine when a transition exists at all. Write $s=\sqrt f$, $u=\sqrt{1-v^2(1-f)}$, and $\mathcal K=s^{-1}-v^2/u$, so that $T=\gam(x^2-\alpha)\mathcal K/(4\pi R x^3)$. With $f_x\equiv \partial_xf=-(x^2-\alpha)/x^2$, the first of \eqref{eq:4.3} at fixed $v$ is equivalent to
\beq
\frac{2x}{x^2-\alpha}-\frac3x+\frac{1}{\mathcal K}\,\frac{f_x}{2}
\left(\frac{v^4}{u^3}-\frac{1}{s^3}\right)=0 ,
\label{eq:4.5}
\eeq
and the second requires the derivative of the left-hand side to vanish as well; solving the pair gives $\alpha_c$ as a function of $v$. The same construction at fixed $\Pi$ applies to $\partial_x\ln T|_{\Pi}$, with $v(x)$ determined implicitly by \eqref{eq:3.3}: writing $\partial_x\ln\Pi|_v$ and $\partial_v\ln\Pi|_x$ for the logarithmic derivatives of the right-hand side of \eqref{eq:3.3}, one has $\partial_xv|_{\Pi}=-(\partial_x\ln\Pi|_v)/(\partial_v\ln\Pi|_x)$, and
\beq
\left.\partial_x\ln T\right|_\Pi=
\frac{2x}{x^2-\alpha}-\frac3x
+\frac{v}{1-v^2}\partial_xv|_\Pi
+\frac{1}{\mathcal K}\left[
\frac{f_x}{2}\left(\frac{v^4}{u^3}-\frac1{s^3}\right)
+\left(-\frac{2v}{u}-\frac{v^3(1-f)}{u^3}\right)\partial_xv|_\Pi
\right]=0 ,
\label{eq:4.6}
\eeq
together with $\partial_x^2T|_\Pi=0$. These equations were solved by continuation; the resulting critical lines are shown in Fig.~\ref{fig:critlines}.

Two structural differences are visible. At fixed $v$ the critical line decreases monotonically but approaches a nonzero limit,
\beq
\alpha_c(0)=(\sqrt5-2)^2\simeq0.055728,\qquad \alpha_c(1)\simeq0.02363 .
\label{eq:4.7}
\eeq
The nonzero limit has a simple origin: writing $\epsilon=1-v^2$, one finds $\gam\mathcal K=\sqrt\epsilon\,(1+f)/(2f^{3/2})+O(\epsilon^{3/2})$, so $T(x)$ differs from its limiting $x$-dependence only by the overall factor $\sqrt\epsilon$ and its extrema survive in the limit. Thus a charge in the intermediate window $\alpha_c(1)<\alpha<\alpha_c(0)$ has a unique critical velocity $v^*(\alpha)$, defined implicitly by
\beq
\alpha_c\bigl(v^*(\alpha)\bigr)=\alpha .
\label{eq:4.8}
\eeq
A transition exists for $v<v^*(\alpha)$ only: for $\alpha<\alpha_c(1)$ every $v$ admits a transition, while for $\alpha>\alpha_c(0)$ none does. At fixed $\Pi$, by contrast, $\alpha_c(\Pi)$ falls continuously to zero at $\Pi\simeq0.289$, so for every $0<\alpha<\alpha_c(0)$ there is a unique critical momentum $\Pi^*(\alpha)$ satisfying $\alpha_c(\Pi^*)=\alpha$, and a transition exists for $\Pi<\Pi^*(\alpha)$. The difference between the ensembles is not the constant multiplier $\gam$, which drops out of the extremum condition at fixed $v$: the boost still shifts the extrema through the $f(x)$-dependent factor $\mathcal K(v,f(x))$, which is why $\alpha_c(v)$ decreases with $v$. At fixed $\Pi$, however, $v(x;\Pi)$ is itself state dependent, and the additional $\partial_xv|_\Pi$ terms in \eqref{eq:4.6} drive $\alpha_c(\Pi)$ continuously to zero, with $v_c$ growing from zero at $\Pi=0$ to about $0.78$ as $\alpha_c\to0$. In particular, the monotonic $T$--$S$ curves seen at large $v$ are not incidental but are dictated by the critical line $\alpha_c$.

The endpoint $v=1$ is degenerate rather than singular in the critical structure. At fixed $f$, with $\varepsilon=1-v^2$, the exact relations give
\begin{align}
E_{\rm BM}&=\frac RG\,\frac{1-f}{2\sqrt f}\,\sqrt\varepsilon+O(\varepsilon^{3/2}),\label{eq:4.9}\\[2pt]
\Pi&=\frac RG\,\frac{1-f}{2\sqrt f\,\sqrt\varepsilon}+O(\sqrt\varepsilon),\label{eq:4.10}\\[2pt]
E=E_{\rm BM}+v\Pi&=\frac RG\,\frac{1-f}{2\sqrt f\,\sqrt\varepsilon}+O(\sqrt\varepsilon).\label{eq:4.11}
\end{align}
in addition to \eqref{eq:3.31}; the exact identity $E_{\rm BM}=\varepsilon\,u\,\Pi/(v\sqrt f)$ shows that the vanishing Helmholtz-like potential and the divergent Legendre momentum are the same effect. Thus $T$ and $E_{\rm BM}$ vanish while $\Pi$ and $E$ diverge as $(1-v^2)^{-1/2}$, so the boost pair $(v,\Pi)$ loses regularity at the null-boost boundary even though the first law keeps its form. In the critical data the rescaled function $T/\sqrt\varepsilon$ has the same $x$-dependence as $T$ up to $O(\varepsilon)$, so the horizontal inflection survives. In the units $R=G=1$ used above the limiting data are $x_c\to0.357391$, $\alpha_c\to0.0236301$, $S_c\to0.401270$ and $T_cR\to0.312297\sqrt\varepsilon$, while $\Omega_c\to0.132780\sqrt\varepsilon$ for $R=G=1$ (that is, $\Omega_c\to(R/G)\,0.132780\sqrt\varepsilon$ in general units). The endpoint also explains the upper bound quoted above: $f_c\to0.6001208$, the value already appearing in $0.422291\le f_c\le0.600121$. For a charge below $\alpha_c(1)$ the coexistence temperature and the latent heat therefore vanish with $\sqrt\varepsilon$ while the entropy jump stays finite; for $\alpha=0.02$ one finds $T_{\rm coex}/\sqrt\varepsilon\to0.319721$ and $\Delta S\to0.457492$ in units $R=G=1$. This is a zero-temperature critical endpoint of the fixed-$v$ ensemble, not the disappearance of criticality; it has no fixed-$\Pi$ counterpart, since there $\alpha_c(\Pi)$ falls to zero at $\Pi\simeq0.289$ while $T_c$ is nearly constant. The ordering of limits is essential: $v\to1$ is taken here at fixed $f>0$; taking $f\to0$ first imposes the geodesic constraint of Sec.~\ref{sec:freefall}, whose conjugate temperature is finite at the horizon.

\begin{figure}[ht]
\centering
\includegraphics[width=0.95\linewidth]{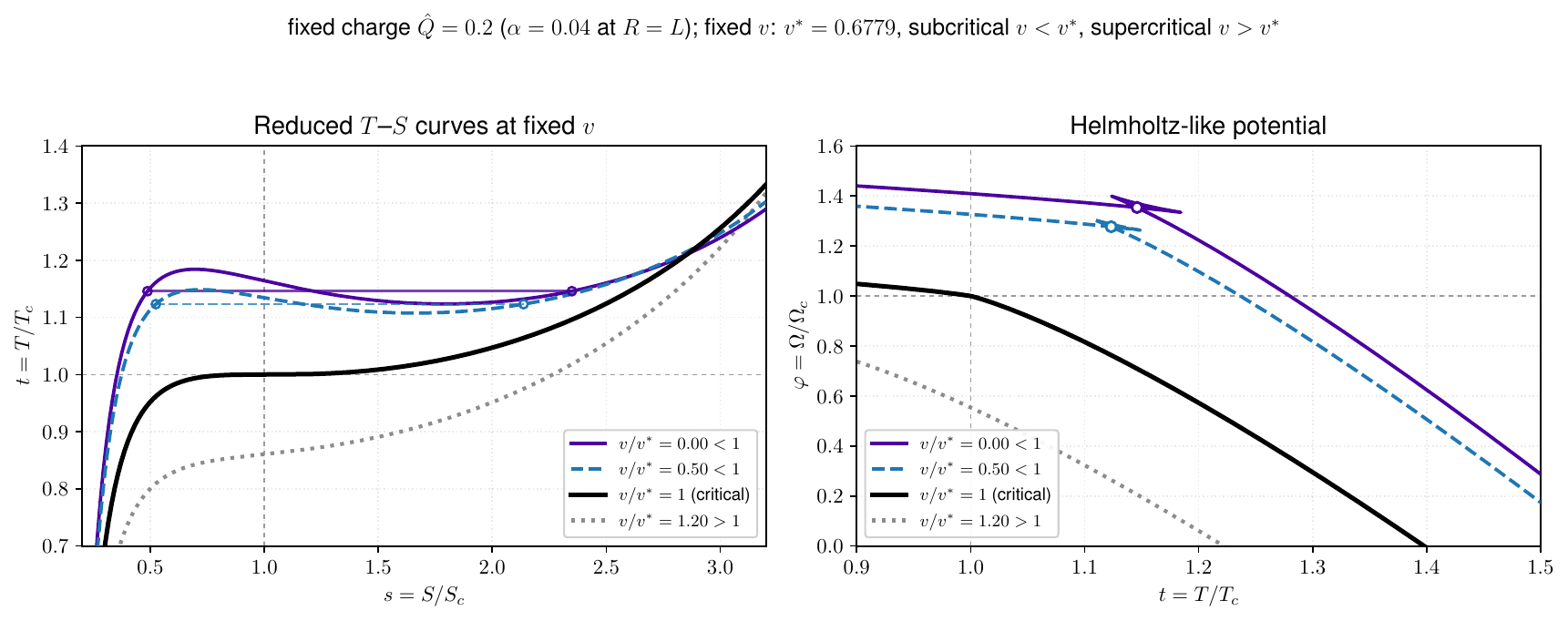}
\caption{Reduced variables in the fixed-$v$ ensemble at the fixed charge $\hatQ=0.2$ ($\alpha=0.04$ at $R=L$). Left: $t=T/T_c$ against $s=S/S_c$; right: $\varphi=\Omega/\Omega_c$ with $\Omega=E_{\rm BM}-TS$. The curves are $v/v^*=0$ and $0.5$ (subcritical, with a transition), $v/v^*=1$ (critical) and $v/v^*=1.2$ (supercritical, no transition). All four curves use the same critical data $(T_c,S_c,\Omega_c)$ at $v^*$, so the critical curve passes through $(t,s,\varphi)=(1,1,1)$. Open circles on the left mark coexisting phases joined by tie lines; on the right they mark the equal-potential crossing. Gray dashed lines indicate the normalization point.}
\label{fig:tsv}
\end{figure}

\begin{figure}[ht]
\centering
\includegraphics[width=0.95\linewidth]{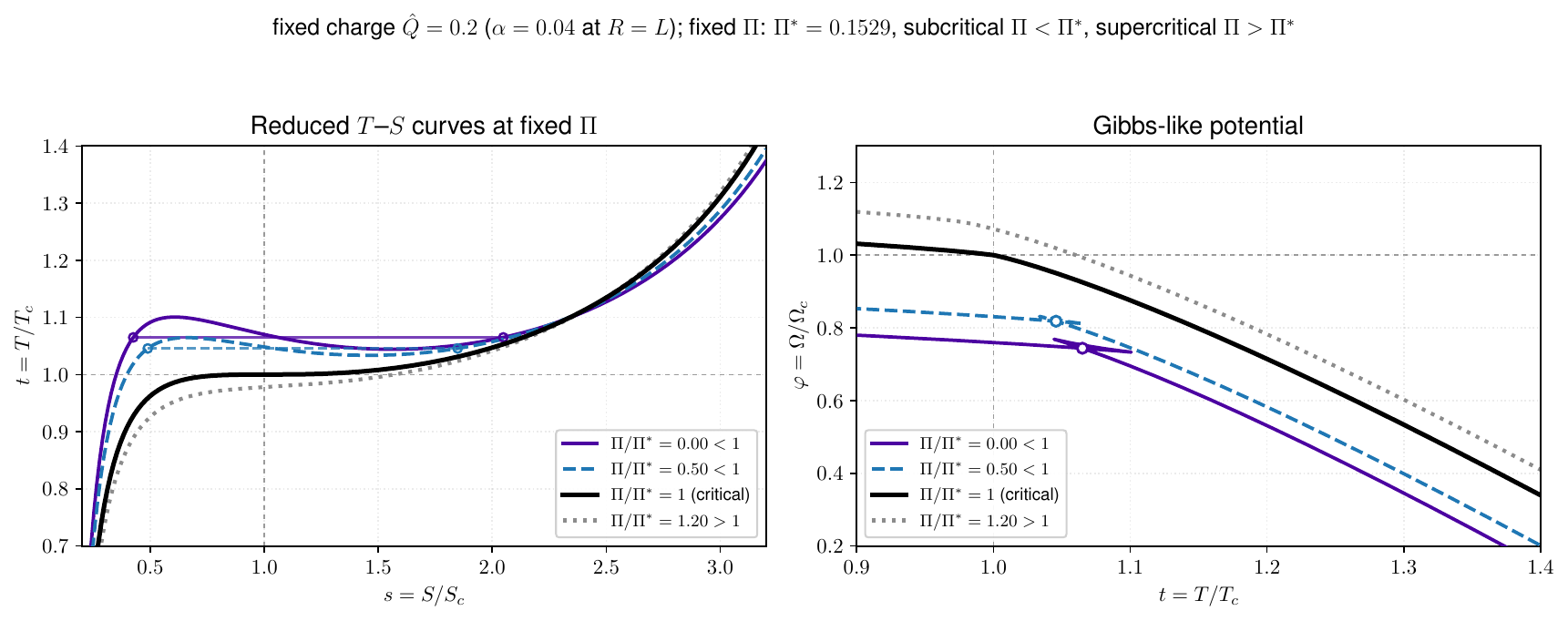}
\caption{Reduced variables in the fixed-$\Pi$ ensemble at the fixed charge $\hatQ=0.2$ ($\alpha=0.04$ at $R=L$). Left: $t=T/T_c$ against $s=S/S_c$; right: $\varphi=\Omega/\Omega_c$ with $\Omega=E-TS$. The curves are $\Pi/\Pi^*=0$ and $0.5$ (subcritical, with a transition), $\Pi/\Pi^*=1$ (critical) and $\Pi/\Pi^*=1.2$ (supercritical, no transition). All curves use the same critical data $(T_c,S_c,\Omega_c)$ at $\Pi^*$, so the critical curve passes through $(1,1,1)$. Open circles and tie lines mark coexisting phases and the equal-potential crossing, as in Fig.~\ref{fig:tsv}.}
\label{fig:tsp}
\end{figure}

To exhibit the transition structure directly, Fig.~\ref{fig:tsv} and Fig.~\ref{fig:tsp} plot reduced curves at the fixed charge $\hatQ=0.2$, equivalently $\alpha=GQ^2/R^2=0.04$ at $R=L$ with $G=L=1$. Fixing $\alpha$ fixes the charge here because the boundary radius $R$, hence $\hatA$, is fixed; this would not hold if $R$ were varied. In contrast to the static theory, where the reduced charge alone labels the curves, here the additional boost member of the pair $(v,\Pi)$ is the control parameter: at this fixed charge the critical controls are $v^*=0.677884$, defined by $\alpha_c(v^*)=0.04$, and $\Pi^*=0.152853$, defined by $\alpha_c(\Pi^*)=0.04$. The plotted controls are specified as ratios $v/v^*$ or $\Pi/\Pi^*$; at this charge $v/v^*=0.5$ corresponds to $v=0.3389$ and $\Pi/\Pi^*=0.5$ to $\Pi=0.07643$. A transition exists for $v/v^*<1$ or $\Pi/\Pi^*<1$ and is absent above these ratios. Every curve in one figure is normalized by the \emph{same} critical data $(T_c,S_c,\Omega_c)$, evaluated at that critical control value:
\beq
t=\frac{T}{T_c},\qquad s=\frac{S}{S_c},\qquad
\varphi=\frac{\Omega}{\Omega_c},\qquad
\Omega=
\begin{cases}
E_{\rm BM}-TS, & \mathrm{fixed}\ v,\\
E-TS, & \mathrm{fixed}\ \Pi ,
\end{cases}
\label{eq:4.12}
\eeq
where $\Omega_c$ is the critical value of the same potential and $S_c=\pi r_{h,c}^2$. The common normalization is $(T_cR,S_c,\Omega_c)=(0.171645,0.663465,0.122084)$ at $v^*$, and $(0.184686,0.760888,0.222296)$ at $\Pi^*$. These are the Legendre-correct potentials: $\dd\Omega=-S\,\dd T-\Pi\,\dd v+\cdots$ at fixed $v$, and $\dd\Omega=-S\,\dd T+v\,\dd\Pi+\cdots$ at fixed $\Pi$. Only differences of $\varphi$ within one ensemble are meaningful, so an additive subtraction constant cancels out of the equal-potential crossing condition.

The $t(s)$ curves at different controls cross at large $s$. This is a projection effect: $v$ or $\Pi$ is itself a state variable, so equal $(S,T)$ for two control values does not identify the same thermodynamic state or signal an extra transition. It reflects the nearly flat boost factor $\gamma\mathcal K$ in that range, while the common large-$s$ rise is dominated by the universal $1/\sqrt f$ behaviour.

Figure~\ref{fig:tsv} shows the fixed-$v$ ensemble at $\hatQ=0.2$. For $v/v^*=0$ and $0.5$, both below unity, the $t(s)$ curves are multivalued: a local maximum at small $s$ and a local minimum at larger $s$ delimit the unstable branch. The corresponding $\varphi(t)$ curves display the swallow tail, whose self-intersection fixes the first-order transition through equality of the two potentials. With the common normalization at $v^*$, the reduced coexistence temperatures are $t_{\rm coex}=1.1460$ and $1.1233$, equivalently $T_{\rm coex}R=0.19670$ and $0.19281$, and the corresponding $\varphi_{\rm coex}=1.3545$ and $1.2773$. At $v/v^*=1$ the two extrema merge into a horizontal inflection at $(t,s,\varphi)=(1,1,1)$, and for $v/v^*=1.2$ both the backbending and the swallow tail are absent. Thus, at fixed charge, increasing the velocity through $v^*(\alpha)$ of \eqref{eq:4.8} terminates the transition, in the same way that increasing the charge through $\alpha_c$ does in the static theory. The loops shrink monotonically with $v$ but do not collapse onto one reduced curve: dividing by the single $T_c(v^*)$ removes only an overall temperature scale, while the $f(R)$-dependent boost factor keeps shifting the extrema. This is the graphical counterpart of the critical-line analysis above.

Figure~\ref{fig:tsp} gives the fixed-$\Pi$ ensemble at the same charge, now with critical control $\Pi^*=0.152853$. For $\Pi/\Pi^*=0$ and $0.5$, both below unity, the reduced coexistence temperatures are $t_{\rm coex}=1.0650$ and $1.0458$, equivalently $T_{\rm coex}R=0.19670$ and $0.19314$, with $\varphi_{\rm coex}=0.7439$ and $0.8182$. At $\Pi/\Pi^*=1$ the extrema merge into the horizontal inflection at $(1,1,1)$, and for $\Pi/\Pi^*=1.2$ the curves are monotonic. The two figures display the same qualitative mechanism---a control-parameter-driven termination of the first-order transition at fixed charge---but with quantitatively different critical controls, $v^*=0.6779$ versus $\Pi^*=0.1529$. Because $\alpha_c(\Pi)$ falls continuously to zero whereas $\alpha_c(v)$ approaches a nonzero limit, every $0<\alpha<\alpha_c(0)$ has a critical momentum, while a finite critical velocity exists only for $\alpha_c(1)<\alpha<\alpha_c(0)$. The difference is most visible in the temperature scale: $T_c$ changes by less than $0.5\%$ across the plotted fixed-$\Pi$ family, whereas it falls by about $7.5\%$ from $v=0$ to $v^*$; the shrinkage of the reduced loops at fixed $\Pi$ is driven mainly by the state-dependent boost $v(x;\Pi)$ entering through \eqref{eq:4.6}, not by a rescaling of temperature. This confirms quantitatively the distinction between the two ensembles anticipated above.

\section{Free-fall observer ensemble}
\label{sec:freefall}

The two isocharge ensembles of Sec.~\ref{sec:phase} fix one member of the boost pair $(v,\Pi)$. A geodesic observer is different: its local speed is fixed by the geometry itself,
\beq
v_{\rm ff}^2(R)=1-f(R),\qquad \gamma_{\rm ff}=f^{-1/2},
\label{eq:5.1}
\eeq
so neither $v$ nor $\Pi$ is an independent control: $\Pi_{\rm ff}=\Pi(v_{\rm ff}(R))$ varies with the state. Free fall therefore defines a third ensemble, specified by the geodesic constraint \eqref{eq:5.1} rather than by fixing a boost variable.

Insert \eqref{eq:5.1} into \eqref{eq:2.12}. With $u_{\rm ff}=\sqrt{1-v_{\rm ff}^2(1-f)}=\sqrt{f(2-f)}$,
\beq
E_{\rm ff}(S,\hatA,\hatQ,N)\equiv E_{\rm BM}(v_{\rm ff},R)
=\frac RG\Big[\sqrt{2-f}-1\Big].
\label{eq:5.2}
\eeq
For large $R$, $\sqrt{2-f}-1=(1-f)/2+O((1-f)^2)$, so $E_{\rm ff}=M-Q^2/(2R)+O(R^{-2})\to M$: the free-fall quasi-local energy approaches the ADM mass, as expected for a large boundary. Because the constraint \eqref{eq:5.1} removes one degree of freedom, $E_{\rm ff}$ is a function of the four extensive variables only, and its conjugates are ordinary partial derivatives. Differentiating \eqref{eq:5.2} gives
\beq
T_{\rm ff}=\frac{T_H}{\sqrt{2-f}},\qquad
\hatP_{\rm ff}=-\frac{\sqrt{2-f}-1}{8\pi R}+\frac{f'(R)}{16\pi\sqrt{2-f}},
\eeq
\beq
\hatPhi_{\rm ff}=\hatPhi_R\sqrt{\frac{f}{2-f}},\qquad
\mu_{\rm ff}=\frac{1}{2N}\left[E_{\rm ff}
-\frac{Q^2}{\sqrt{2-f}}\left(\frac1{r_h}-\frac1R\right)\right].
\label{eq:5.4}
\eeq
The extra factor $\sqrt f$ in $\hatPhi_{\rm ff}$ comes from the charge dependence of the metric function: $\partial_{\hatQ}f=-2G\sqrt f\,\hatPhi_R/R$, so $\partial_{\hatQ}E_{\rm ff}=(R/G)(-\partial_{\hatQ}f)/(2\sqrt{2-f})=\sqrt f\,\hatPhi_R/\sqrt{2-f}$, whereas the $S$, $\hatA$ and $N$ derivatives of $f$ contain no $\hatPhi_R$ and produce no such factor.

It is worth writing out explicitly why the momentum-work term disappears. In the fixed-$v$ ensemble the first law \eqref{eq:3.6} reads
\[
\dd E_{\rm BM}=T\,\dd S-\hatP_*\,\dd\hatA+\hatPhi\,\dd\hatQ+\mu\,\dd N-\Pi\,\dd v ,
\]
and the last term is real and nonzero on the free-fall trajectory: inserting \eqref{eq:5.1} into \eqref{eq:3.3} gives
\[
\Pi_{\rm ff}=\frac RG\,\frac{\sqrt{1-f}\,\bigl(\sqrt{2-f}-1\bigr)}{f\sqrt{2-f}}\ne0\qquad(0<f<1).
\]
What the geodesic constraint changes is not the magnitude of $\Pi$ but the independence of $\dd v$: since $v_{\rm ff}=v_{\rm ff}(S,\hatA,\hatQ,N)$,
\[
\dd v_{\rm ff}=\partial_Sv_{\rm ff}\,\dd S+\partial_{\hatA}v_{\rm ff}\,\dd\hatA+\partial_{\hatQ}v_{\rm ff}\,\dd\hatQ+\partial_Nv_{\rm ff}\,\dd N .
\]
Substituting into $-\Pi\,\dd v$ and collecting the coefficient of each extensive differential gives $\partial_\xi E_{\rm ff}=\partial_\xi E_{\rm BM}|_v-\Pi\,\partial_\xi v_{\rm ff}$, so the momentum work is absorbed into the conjugates,
\[
T_{\rm ff}=T-\Pi\,\partial_Sv_{\rm ff},\qquad
\hatP_{\rm ff}=\hatP_*+\Pi\,\partial_{\hatA}v_{\rm ff},\qquad
\hatPhi_{\rm ff}=\hatPhi-\Pi\,\partial_{\hatQ}v_{\rm ff},\qquad
\mu_{\rm ff}=\mu-\Pi\,\partial_Nv_{\rm ff},
\]
with every fixed-$v$ quantity on the right evaluated at $v=v_{\rm ff}$; the sign of the $\hatA$ term follows from $\partial_{\hatA}E_{\rm BM}|_v=-\hatP_*$. The differential is therefore
\beq
\dd E_{\rm ff}=T_{\rm ff}\,\dd S-\hatP_{\rm ff}\,\dd\hatA+\hatPhi_{\rm ff}\,\dd\hatQ+\mu_{\rm ff}\,\dd N ,
\label{eq:5.5}
\eeq
with no independent momentum-work channel, because $v$ is fixed by the geometry and is no longer an independent control variable. At $v=0$ the same term is absent for a different reason: $\Pi\equiv0$ by \eqref{eq:3.3}, so $-\Pi\,\dd v$ vanishes trivially. Under the RPS scaling \eqref{eq:3.25}, $f$ and $v_{\rm ff}$ are invariant and $E_{\rm ff}\propto R/G$ is homogeneous of degree one, so the Euler relation
\beq
E_{\rm ff}=T_{\rm ff}S-\hatP_{\rm ff}\hatA+\hatPhi_{\rm ff}\hatQ+\mu_{\rm ff}N
\label{eq:5.6}
\eeq
and the Gibbs--Duhem relation $-S\,\dd T_{\rm ff}+\hatA\,\dd\hatP_{\rm ff}-\hatQ\,\dd\hatPhi_{\rm ff}-N\,\dd\mu_{\rm ff}=0$ hold exactly. The free-fall ensemble thus reproduces the full RPS structure without assuming a fixed $v$ or $\Pi$, closing the radial part of the open problem quoted in Sec.~\ref{sec:intro}; angular motion and detector-based interpretations remain open.

The temperature \eqref{eq:5.4} is finite at the horizon: $T_{\rm ff}\to T_H/\sqrt2$ as $R\to r_h$, and $T_{\rm ff}\to T_H$ as $R\to\infty$. This should be contrasted with \eqref{eq:3.15} evaluated at $v=v_{\rm ff}$, which diverges as $f\to0$ because $\gam=f^{-1/2}$; that divergence belongs to the fixed-$v$ ensemble, not to free fall. The qualitative behavior---finite at the horizon and approaching $T_H$ at infinity---agrees with the locally defined free-fall temperature of \cite{FF}, but the value $T_{\rm ff}(r_h)=T_H/\sqrt2$ is specific to the thermodynamic conjugate of $E_{\rm ff}$ and is not a detector response function.

The phase structure differs from the two isocharge ensembles. Writing $x=r_h/R$ and $\alpha=GQ^2/R^2$,
\beq
T_{\rm ff}R=\frac{x^2-\alpha}{4\pi x^3\sqrt{1+x+\alpha/x-\alpha}} .
\label{eq:5.7}
\eeq
The stationary condition $\partial_x(T_{\rm ff}R)=0$ reduces to $2hx(3\alpha-x^2)=(x^2-\alpha)^2$ with $h=1+x+\alpha/x-\alpha$. For every physical $\alpha$ this equation has a single root, so $T_{\rm ff}(x;\alpha)$ has one local maximum and no minimum: there is no van der Waals loop, no equal-potential crossing and no critical point at fixed charge. The maximum does imply a stability turnover: beyond it $\partial_xT_{\rm ff}<0$ (and at fixed $R$, $\partial_ST_{\rm ff}<0$), so the heat capacity changes sign. This spinodal-like point has no coexisting second branch and therefore no first-order transition. By contrast the static ensemble $T_HR=(x^2-\alpha)/(4\pi x^3\sqrt f)$ has two extrema for $\alpha<\alpha_c=(\sqrt5-2)^2$. The absence of a transition is thus a property of the free-fall constraint, not a failure of the construction: the observer's speed tracks the horizon radius through \eqref{eq:5.1}, so the control parameter that drives the transition in the isocharge ensembles is no longer available.

\section{Proper acceleration and the Unruh interpretation}
\label{sec:unruh}

It remains to ask whether the moving observer carries a proper acceleration and, if so, whether an Unruh temperature should be appended to \eqref{eq:3.15}. The acceleration is nonzero and grows with the boost, but the resulting $a/2\pi$ coincides with the thermodynamic temperature only in a particular limit. Throughout, $v$ denotes the instantaneous local velocity relative to the static frame at the boundary; the accelerated worldline considered below keeps this local velocity fixed while the observer moves through a family of static frames, so $a=\gamma a_{\rm stat}(R)$ varies with $R$ and is not a constant proper acceleration. The relation between $T$ and $a/2\pi$ is examined below.

The static observer $u_{\rm s}^\mu=f^{-1/2}\delta^\mu_t$ at $r=R$ is not inertial; its four-acceleration $a_{\rm s}{}^\mu=u_{\rm s}^\nu\nabla_\nu u_{\rm s}^\mu$ has magnitude
\beq
a_{\rm stat}=\frac{f'(R)}{2\sqrt{f(R)}}=\frac{G\,|MR-Q^2|}{R^3\sqrt{f(R)}} .
\label{eq:6.1}
\eeq
Consider the family of observers that maintain a constant local velocity $v$ with respect to this static frame,
$u^\mu=\gam(u_{\rm s}^\mu+v\,n^\mu)=\gam f^{-1/2}\delta^\mu_t+\gam v\sqrt f\,\delta^\mu_r$. Holding $v$ constant along the worldline, the only nonvanishing components of $a^\mu=u^\nu\nabla_\nu u^\mu$ are
\beq
a^t=\frac{\gam^2 v f'}{2f},\qquad a^r=\frac{\gam^2 f'}{2},
\label{eq:6.2}
\eeq
so that
\beq
a(v)=\sqrt{-f\,(a^t)^2+f^{-1}(a^r)^2}=\gam\,\frac{f'}{2\sqrt f}=\gam\,a_{\rm stat}.
\label{eq:6.3}
\eeq
The boost amplifies the proper acceleration by $\gam$. (A freely falling observer is the other extreme: $a=0$, but then $v$ is not constant and is fixed instead by $v_{\rm ff}^2=1-f$.)

The Unruh temperature associated with \eqref{eq:6.3} is
\beq
T_{\rm U}(v)=\frac{a(v)}{2\pi}=\frac{\gam f'(R)}{4\pi\sqrt{f(R)}} .
\label{eq:6.4}
\eeq
Since $f'(r_h)=4\pi T_H$, one has $T_{\rm U}\to\gam T_H/\sqrt f=\gam T_R$ as $R\to r_h$. Writing the thermodynamic temperature \eqref{eq:3.15} as $T=T_R\,\Theta$ with
\beq
\Theta(v,f)=\gam\left[1-\frac{v^2\sqrt f}{\sqrt{1-v^2+v^2f}}\right],
\label{eq:6.5}
\eeq
its limiting behavior is $\Theta\to\gam$ for $f\to0$ and $\Theta\to1/\gam$ for $f\to1$. Hence at fixed $v$ and near the horizon $T\to\gam T_R\simeq T_{\rm U}$ (Eddington--Ott), whereas at infinity $a_{\rm stat}\to0$ and $T\to T_H/\gam$ (Einstein--Planck). These two regimes are the endpoints of a single formula, not competing transformation laws; their precise relation to detector temperatures is examined below.

For $0<f\le1$ and $0\le v<1$ the boost factor \eqref{eq:6.5} is bounded by
\beq
\frac1\gam\ \le\ \Theta(v,f)\ \le\ \gam .
\label{eq:6.6}
\eeq
The upper bound follows from $\Theta/\gam=1-v^2\sqrt f/u\le1$, with $u=\sqrt{1-v^2(1-f)}$. For the lower bound, $\Theta\gam=\gam^2(1-v^2\sqrt f/u)\ge1$ is equivalent to $u\ge\sqrt f$, which holds because $u^2-f=(1-v^2)(1-f)\ge0$. Both bounds are saturated at $v=0$; the lower one is additionally saturated as $f\to1$ and the upper one as $f\to0$.

The position of $\Theta$ between the two bounds is controlled by $f(R)$, hence by the static-frame acceleration \eqref{eq:6.1}: a large $a_{\rm stat}$ (observer near the horizon) pushes the transformation toward $\gam$, while a vanishing $a_{\rm stat}$ (observer far away) recovers $1/\gam$. For Schwarzschild ($G=M=1$, $v=0.6$):

\begin{table}[ht]
\centering
\caption{The boost factor $\Theta$, its bounds $1/\gamma$ and $\gamma$, and the ratio $T/T_{\rm U}$ for Schwarzschild ($G=M=1$, $v=0.6$) at several boundary radii.}
\label{tab:unruh}
\begin{tabular}{cccccc}
\toprule
$R$ & $f(R)$ & $\Theta$ & $1/\gam$ & $\gam$ & $T/T_{\rm U}$ \\
\midrule
2.05  & 0.0244 & 1.163 & 0.800 & 1.250 & 0.98 \\
2.5   & 0.200  & 1.012 & 0.800 & 1.250 & 1.26 \\
4.0   & 0.500  & 0.899 & 0.800 & 1.250 & 2.88 \\
10.0  & 0.800  & 0.832 & 0.800 & 1.250 & 16.6 \\
100.0 & 0.980  & 0.803 & 0.800 & 1.250 & 1606 \\
\bottomrule
\end{tabular}
\end{table}

The last column is a numerical comparison of two different quantities, not an identification of $T$ with a detector response temperature. Close to the horizon (at fixed $v$) $T/T_{\rm U}\simeq1$: the thermodynamic temperature agrees with the boosted observer's Unruh temperature to leading order. Far away the acceleration and its Unruh temperature die off, yet $T$ remains finite and obeys the Planck law, because there the temperature is set by the Hawking bath rather than by the detector's acceleration.

The quantity $T=\partial_SE_{\rm BM}$ is the thermodynamic conjugate of the horizon entropy in the fixed-$v$ ensemble. It should not be confused with the response temperature of an Unruh--DeWitt detector, which depends on the quantum state of the field as well as on the worldline \cite{UdW,LM}. From \eqref{eq:3.15} and \eqref{eq:6.4} one finds
\beq
\frac{T}{T_{\rm U}}=\frac{4\pi T_H}{f'(R)}\left(1-\frac{v^2\sqrt f}{u}\right),
\label{eq:6.7}
\eeq
which equals unity only in the limit $v$ fixed and $R\to r_h$ (where $f'\to4\pi T_H$). At finite $R$ the two quantities differ, as the table above illustrates. For example, at fixed $f=1/2$ (Schwarzschild $R=4M$) and $v\to1$, $T\to0$ while $a\to\infty$ and $T_{\rm U}\to\infty$; at $v=0.999$ one finds $T/T_{\rm U}\simeq0.012$. Conversely, a geodesic observer has $a=0$ but \eqref{eq:3.15} with $v_{\rm ff}=\sqrt{1-f}$ diverges as $f\to0$, signalling the breakdown of the fixed-$v$ ensemble. Neither limit supports an identification of $T$ with $a/2\pi$.

What the calculation does show is that the same Lorentz boost that produces $a=\gamma a_{\rm stat}$ also produces the factor $\gamma\mathcal K$ in the intensives: the Einstein--Planck law is the $f\to1$ end point of one formula, and an Eddington--Ott-like enhancement is its $f\to0$ end point. No additional Unruh term has been inserted into the first law \eqref{eq:3.7}; whether an operationally defined detector temperature coincides with $T$ in a given quantum state requires a separate detector calculation \cite{UdW}. We therefore refrain from claiming that the Unruh contribution is ``already contained'' in $E_{\rm BM}$ in any stronger sense than this shared boost origin.

\section{Conclusions and outlook}
\label{sec:concl}

The quasi-local RPS thermodynamics of \cite{I} has been extended to a radially moving observer. Taking $E_{\rm BM}(v,R)$ as a potential at fixed $v$ and adding the Tolman momentum work term $v\,\dd \Pi$ gives the relative momentum \eqref{eq:3.3} and the energy potential $E=E_{\rm BM}+v\Pi$, which obeys the first law \eqref{eq:3.7}. A single master formula \eqref{eq:3.10} yields the four intensives \eqref{eq:3.15}--\eqref{eq:3.18}, reducing to the static results at $v=0$, and the first law, Euler relation, Gibbs--Duhem relation, homogeneity and Legendre duality hold simultaneously.

At fixed $R$ the temperature reduces to the Tolman value at $v=0$, and at fixed $v$ it approaches $T_H/\gamma$ as $R\to\infty$; at fixed $f$ it vanishes as $v\to1$, ending the fixed-$v$ critical line at a zero-temperature endpoint with $x_c\to0.357391$, $\alpha_c\to0.0236301$, $T_cR\to0.312297\sqrt{1-v^2}$ and a finite entropy jump \eqref{eq:4.9}--\eqref{eq:4.11}. In the fixed-$v$ isocharge ensemble the critical point shifts with $v$ \eqref{eq:4.3}; fixing $\Pi$ instead at the same fixed charge gives the critical line \eqref{eq:4.4}: over $\Pi\in[0,0.15]$ the critical temperature changes by less than $0.5\%$, while the critical charge and entropy decrease by about $27\%$ and $13\%$. This contrast follows from the Legendre structure \eqref{eq:3.9}.

A structural point deserves explicit emphasis. In earlier RPS thermodynamics the temperature and the electric potential are fixed independently of the first law, typically by the surface gravity (together with a Tolman redshift in the quasilocal description) and by horizon data, and the first law is then checked. Here, by contrast, both $T$ and $\Pi$ are introduced as conjugates of the single geometric potential: $T=\partial_SE_{\rm BM}|_v$ in \eqref{eq:3.15} and $\Pi=-\partial_vE_{\rm BM}$ in \eqref{eq:3.1}. Neither has a definition independent of this potential before the first law \eqref{eq:3.7} is written down. The present RPS framework should therefore not be read as a proof of the first law. Its rationale is the weaker but nontrivial fact that these conjugates reproduce the complete RPS thermodynamic pattern: first-order Euler homogeneity, the Euler relation \eqref{eq:3.22}, the Gibbs--Duhem relation \eqref{eq:3.24}, Legendre duality of $(v,\Pi)$, and the phase-transition and critical structure of Sec.~\ref{sec:phase}. An independent determination of $T$ and $\Pi$, for instance from a detector response or a momentum flux, remains an open problem.

A boosted observer at fixed $v$ has proper acceleration $a=\gamma a_{\rm stat}$ \eqref{eq:6.3}. The boost factor \eqref{eq:6.5} obeys $1/\gamma\le\Theta\le\gamma$ \eqref{eq:6.6}: the Planck law is its $f\to1$ limit, and at fixed $v$ the temperature approaches the local Unruh temperature to leading order as $R\to r_h$. The quantity $T$ is the thermodynamic conjugate of the horizon entropy rather than an operationally defined detector temperature, and no extra Unruh term has been added to the first law. The fundamental relation for free fall that does not assume a fixed $v$ or $\Pi$ is now given in Sec.~\ref{sec:freefall}: $E_{\rm ff}$ of \eqref{eq:5.2} obeys the first law \eqref{eq:5.5}, the Euler relation \eqref{eq:5.6} and the Gibbs--Duhem relation, with $T_{\rm ff}=T_H/\sqrt{2-f}$ finite at the horizon, but the fixed-charge phase transition is absent because the geodesic constraint removes the independent boost control. A detector calculation for these trajectories, angular motion, and the relation between \eqref{eq:3.24} and the invariance discussed in \cite{III} remain open questions.

\section*{Acknowledgment}
This work is supported by the National Natural Science Foundation 
of China under grant No. 12275138. While preparing this manuscript, 
the AI tool WorkBuddy was used with the Hy4 model for numerical checks
and the Hy4-flash model for language editing. 

\section*{Data Availability Statement} 
This research makes no use of new data. 

\section*{Declaration of competing interest}
The authors declare no competing interest.


\appendix
\section{Derivation of the conjugate variables}
\label{app:intensive}

We collect the algebra quoted without proof in Sec.~\ref{sec:mom}. Write $s=\sqrt f$, $u=\sqrt{1-v^2(1-f)}$ and $\gam=(1-v^2)^{-1/2}$. From $u^2-f=(1-v^2)(1-f)$ one has
\beq
u\ge s,\qquad (u-s)(u+s)=\frac{1-f}{\gam^2},\quad\text{i.e.}\quad 1-f=\gam^2(u-s)(u+s).
\label{eq:A.1}
\eeq

At fixed $(S,\hatA,\hatQ,N)$ the metric function $f(R)$ is fixed, so $\partial_vf=0$, $\partial_v\gam=\gam^3v$ and $\partial_vu=-(1-f)v/u$. Differentiating $E_{\rm BM}=(\gam R/G)(u-s)$ gives
\beq
\partial_vE_{\rm BM}=\frac RG\left[\gam^3v(u-s)-\gam\,\frac{(1-f)v}{u}\right]
=\frac RG\,\gam^3v\,(u-s)\left[1-\frac{u+s}{u}\right]
=-\frac RG\,\gam^3v\,s\,\frac{u-s}{u},
\eeq
where \eqref{eq:A.1} was used in the second equality. Hence $\Pi=-\partial_vE_{\rm BM}$ is the first expression in \eqref{eq:3.3}. In the limit $f\to1$, $u-s\simeq(1-f)/(2\gam^2)$ and $R(1-f)/G\to2E_0$, so $\Pi\to\gam E_0v$, consistently with \eqref{eq:3.30}.

For any $\xi\in\{S,\hatA,\hatQ,N\}$ one has $\partial_\xi u=(v^2/2u)\partial_\xi f$ and $\partial_\xi s=(1/2s)\partial_\xi f$, hence
\beq
\partial_\xi(u-s)=-\frac12\left(\frac1s-\frac{v^2}{u}\right)\partial_\xi f=-\frac12\mathcal K\,\partial_\xi f,
\qquad \mathcal K=\frac1{\sqrt f}-\frac{v^2}{u},
\eeq
which together with $\partial_\xi(R/G)$ gives \eqref{eq:3.10}. Using $f(R)=1-(r_h+GQ^2/r_h)/R+GQ^2/R^2$ and $\partial_{r_h}f=-(1-GQ^2/r_h^2)/R=-4\pi T_Hr_h/R$, one obtains
\beq
\partial_Sf=-\frac{2GT_H}{R},\qquad
\partial_{\hatA}f=\frac{G}{8\pi R}f'(R),\qquad
\partial_{\hatQ}f=-\frac{2GQ}{R}\frac{\sqrt G}{L}\left(\frac1{r_h}-\frac1R\right),
\eeq
and $\partial_{\hatA}(R/G)=1/(8\pi R)$. At fixed $(S,\hatA,\hatQ,L)$, $G\propto N^{-1}$, $r_h,R\propto G^{1/2}\propto N^{-1/2}$ and $Q\propto N^{-1/2}$; hence $r_h/R$ is invariant, $GQ^2\propto N^{-2}$, and $GQ^2/(r_hR)$ and $GQ^2/R^2$ scale as $N^{-1}$. This should be distinguished from the RPS scaling \eqref{eq:3.25}, where $\hatQ$ is scaled together with $N$ so that $GQ^2$ is invariant. The $N^{-1}$ terms in $f$ therefore come from $GQ^2/(r_hR)$ and $GQ^2/R^2$, giving
\beq
\partial_N\!\left(\frac RG\right)=\frac{R}{2GN},\qquad
\partial_Nf=\frac{GQ^2}{NR}\left(\frac1{r_h}-\frac1R\right).
\eeq
Substituting these into \eqref{eq:3.10} yields \eqref{eq:3.15}--\eqref{eq:3.18} directly.

Under the RPS scaling \eqref{eq:3.25}, $G\to G/\lambda$ while $r_h=\sqrt{GS/\pi}$, $R=\sqrt{G\hatA/(4\pi)}$ and $Q=\hatQ/\sqrt N$ obey $r_h\to r_h$, $R\to R$, $Q\to\sqrt\lambda\,Q$. Thus $GQ^2\to GQ^2$, $f\to f$, $u\to u$, and $E_{\rm BM}\propto R/G\to\lambda E_{\rm BM}$, $\Pi\propto R/G\to\lambda \Pi$. Euler's theorem applied at fixed $v$ then gives \eqref{eq:3.21}, and adding $v\Pi$ gives \eqref{eq:3.22}.

\section{The isocharge critical point}
\label{app:critical}

At fixed $R$ (hence fixed $\hatA$) introduce the dimensionless variables $x=r_h/R$ and $\alpha=GQ^2/R^2$. Then
\beq
f=1-x-\frac\alpha x+\alpha=\frac{(1-x)(x-\alpha)}{x},\qquad
T_R=\frac{x^2-\alpha}{4\pi R\,x^3\sqrt f}.
\label{eq:B.1}
\eeq
Since $T_R^2\propto(x^2-\alpha)^2/[x^5(1-x)(x-\alpha)]$, the stationary points of $T_R$ at fixed $\alpha$ satisfy
\beq
\frac{4x}{x^2-\alpha}-\frac5x+\frac1{1-x}-\frac1{x-\alpha}=0,
\label{eq:B.2}
\eeq
and criticality additionally requires the second derivative of $T_R$ to vanish. Solving the two equations gives $\alpha=x^2/5$ and $x^2-10x+5=0$; the root in $0<\alpha<x<1$ is
\beq
x_c=5-2\sqrt5,\qquad \alpha_c=(\sqrt5-2)^2=\frac{x_c^2}{5}.
\label{eq:B.3}
\eeq
Indeed, inserting $\alpha=x^2/5$ into \eqref{eq:B.2} cancels the first two terms, leaving $x(1-x/5)=1-x$, i.e.\ $x^2-10x+5=0$; the second-derivative condition is then also satisfied. At the critical point $f_c=4x_c/5$ and
\beq
T_c=\frac{x_c^2-\alpha_c}{4\pi R\,x_c^3\sqrt{f_c}}
=\frac{\sqrt5}{10\pi R\,x_c^{3/2}}
=\frac{(2+\sqrt5)^{3/2}}{5^{5/4}\sqrt\pi L}\frac{N^{1/2}}{\hatA^{1/2}},
\label{eq:B.4}
\eeq
where $x_c=\sqrt5/(2+\sqrt5)$, $R=\sqrt{G\hatA/(4\pi)}$ and $G=L^2/N$ were used. Moreover $S_c=\pi R^2x_c^2/G=x_c^2\hatA/4=5\hatA/[4(2+\sqrt5)^2]$ and $\hatQ_c=Q\sqrt N=\sqrt{\alpha_c\hatA N/(4\pi)}=(\sqrt5-2)\sqrt{\hatA N}/(2\sqrt\pi)$, reproducing \eqref{eq:4.1}.

For $v\neq0$ one replaces $T_R$ in \eqref{eq:B.1} by $T=\gam(x^2-\alpha)\mathcal K/(4\pi R x^3)$ with $\mathcal K=1/\sqrt f-v^2/u$; the derivatives in \eqref{eq:4.3} are taken at fixed $\alpha$ and $v$, and are solved numerically in Sec.~\ref{sec:phase}.

\end{document}